\documentclass[aps,prl,twocolumn,superscriptaddress,nobalancelastpage]{revtex4-2}

\usepackage[british]{babel}
\usepackage[babel=true]{csquotes}
\usepackage{graphicx}

\usepackage[colorlinks=true,linkcolor=blue,citecolor=blue,urlcolor=blue]{hyperref}

\usepackage{amsmath}
\usepackage{amssymb}
\usepackage{mathtools}
\usepackage{physics}
\usepackage{siunitx}
\usepackage{booktabs}

\usepackage[nopostdot,style=super,nonumberlist,toc,nogroupskip]{glossaries}
\glsdisablehyper

\newacronym{soi}{SOI}{silicon-on-insulator}
\newacronym{tpi}{TPI}{two-photon interference}
\newacronym{snspd}{SNSPD}{superconducting nanowire single-photon detector}
\newacronym{hwp}{HWP}{half-wave plate}
\newacronym{qwp}{QWP}{quarter-wave plate}
\newacronym{pbs}{PBS}{polarizing beam splitter}
\newacronym{mmi}{MMI}{multi-mode interferometer}
\newacronym{gc}{GC}{grating coupler}
\newacronym{mzi}{MZI}{Mach--Zehnder interferometer}
\newacronym{2dc}{2DGC}{two-dimensional grating coupler}
\newacronym{mle}{MLE}{maximum likelihood estimation}
\newacronym{mbqc}{MBQC}{measurement-based quantum computing}
\newacronym{eom}{EOM}{electro-optic modulator}
\newacronym{spdc}{SPDC}{spontaneous parametric down-conversion}
\newacronym{qd}{QD}{quantum dot}

\newcommand{\affiliationQIT}{\affiliation{Institute for Quantum Information and Technology, University of Stuttgart, Allmandring 3, 70569 Stuttgart, Germany}}
\newcommand{\affiliationIQSTST}{\affiliation{Center for Integrated Quantum Science and Technology (IQST), Allmandring 3, 70569 Stuttgart, Germany}}

\newcommand{\affiliationJMU}{\affiliation{Julius-Maximilians-Universität Würzburg, Physikalisches Institut and Würzburg-Dresden Cluster of Excellence ctd.qmat, Am Hubland, 97074 Würzburg, Germany}}
\newcommand{\affiliationKIT}{\affiliation{Karlsruhe Institute of Technology, Institute of Photonics and Quantum Electronics (IPQ), Engesserstr. 5, 76131 Karlsruhe, Germany}}
\newcommand{\affiliationIQSTKR}{\affiliation{Center for Integrated Quantum Science and Technology (IQST), Engesserstr. 5, 76131 Karlsruhe, Germany}}
\newcommand{\gtwo}{\ensuremath{g^{(2)}(0)}}

\begin{document}

\renewcommand{\figurename}{Fig.}

\title{Entangling telecom quantum-dot photons on a silicon chip in a deployed network}

\author{Jonas C. J. Zatsch}
\author{Nico Hauser}\author{Dominik P. Poppe}
\affiliationQIT{}
\affiliationIQSTST{}
\author{Yorick Reum}
\affiliationJMU{}
\author{Tobias Huber-Loyola}
\affiliationJMU{}
\affiliationKIT{}
\affiliationIQSTKR{}
\author{Andreas T. Pfenning}
\author{Sven Höfling}
\affiliationJMU{}
\author{Stefanie Barz}
\email[Corresponding author. Email: ]{barz@qit.uni-stuttgart.de}
\affiliationQIT{}
\affiliationIQSTST{}

\date{\today}

\begin{abstract}
	Quantum networks promise secure communication and the delegation of computations to remote quantum servers.
	Their nodes must work with existing fibre infrastructure. 
	Quantum dots emit single photons on demand at telecom wavelengths, and silicon photonic chips process photons in a compact, stable and mass-manufacturable way. 
	However, the two have not yet been combined across a deployed network. 
	Here we send single photons from a telecom quantum dot through deployed fibre to a silicon photonic chip in another building. 
	The photons arrive highly indistinguishable, with a two-photon interference visibility of $\SI{92.6 \pm 0.4}{\%}$. 
	An on-chip gate entangles them into a cluster state with $\SI{86.7 \pm 1.1}{\%}$ fidelity. 
	To our knowledge, this is the first entangling gate on silicon for telecom quantum-dot photons. 
	Using this state, we demonstrate delegated quantum computing as a proof of concept. 
	Our results show that telecom quantum dots and silicon photonics can serve as nodes of fibre-based quantum networks.
\end{abstract}

\maketitle

\section{Introduction}
Quantum networks connect distant quantum devices via quantum links and enable applications such as secure quantum communication, distributed quantum computing, and the delegation of computational tasks to remote quantum servers~\cite{Kimble2008,Broadbent2009,Barz2012,Fitzsimons2017,Wehner2018,Main2025}. 
Each network node generates, processes, and detects qubits, and compact, reconfigurable nodes allow such networks to scale beyond laboratory demonstrations. 
Photons are ideal carriers of quantum information in these networks, as they travel through existing fibre infrastructure with low loss~\cite{Northup2014,Wehner2018}.

\Glspl{qd} generate single photons deterministically, offering an advantage over probabilistic sources based on \gls{spdc}~\cite{Christ2012,Lodahl2015,Senellart2017,Couteau2018,Kaneda2019}. 
\Glspl{qd} emitting in the optical C-band are directly compatible with deployed fibre infrastructure~\cite{Yu2023,Heindel2023,Strobel2024,Kim2025,Hauser2026}. 
Processing photonic qubits in a network node requires circuits that remain phase-stable during long-term operation and that scale to large numbers of modes. 
Integrated photonic circuits meet both requirements~\cite{Politi2008,Pelucchi2021,Wang2020}. 
Combining \gls{qd} sources with integrated photonic circuits is therefore a promising approach for quantum technologies~\cite{Pooley2012,Bauer2021,Sund2023,Maring2024}. 
\Gls{soi} circuits are fabricated with CMOS-compatible processes, offer a small footprint, and can be reconfigured using thermo-optic phase shifters~\cite{Silverstone2016,Qiang2018,Adcock2021,PsiQuantum2025}. 
As silicon is transparent in the optical C-band, these chips are a natural match for telecom \gls{qd} sources~\cite{Bauer2021,Burakowski2024}. 
While integrated two-photon gates have been realized with near-infrared \gls{qd} photons~\cite{Pooley2012,Maring2024}, telecom \gls{qd} photonic qubits have so far not been processed on a silicon chip.

Here, we combine a telecom \gls{qd} source and a silicon photonic circuit at two nodes of the Stuttgart Quantum Network~\cite{SQuaD_Testbeds}, a multi-node network spanning the university campus and the city of Stuttgart. 
At the first node, a \gls{qd} emitting in the optical C-band~\cite{Hauser2026_2} provides single photons. 
At the second node, an \gls{soi} chip processes the photonic qubits. 
Together, the two nodes form a client-server architecture for delegated quantum computing, in which a client with limited quantum resources delegates a computation to a more powerful quantum server~\cite{Wiesner2026}. 
As a proof of concept, we implement delegated \gls{mbqc} with remote state preparation. 
Our results show that telecom \glspl{qd} and integrated photonics can be combined across a field-deployed network, establishing a platform for delegated photonic quantum computing.

\section{Results}
\begin{figure*}
	\includegraphics[width=\textwidth]{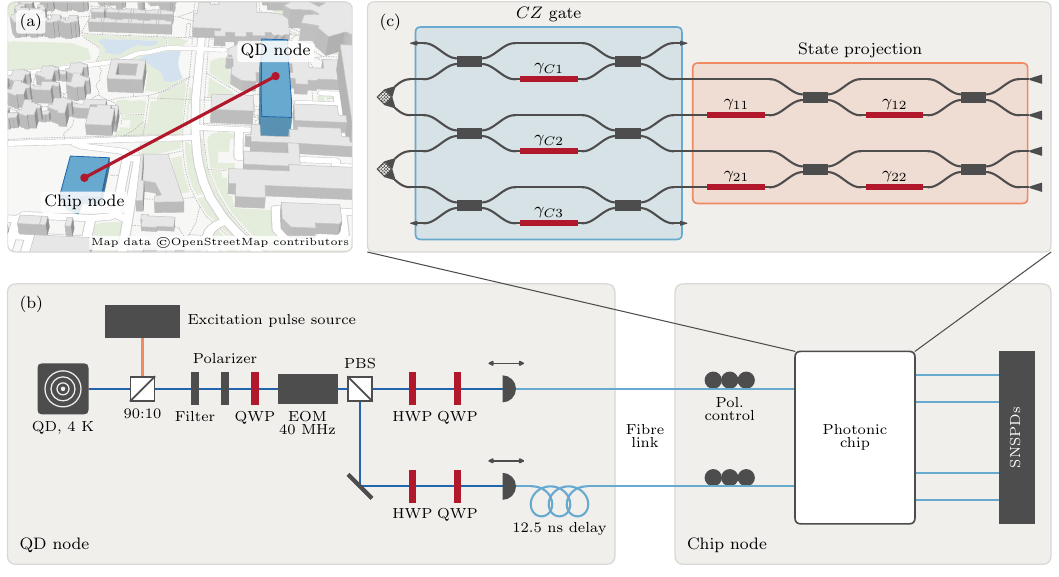}
	\caption{
        \label{fig:setup/setup}
		\textbf{(a)} Visualization of the quantum network infrastructure.
		Single-mode optical fibres connect two labs of the Stuttgart Quantum Network~\cite{SQuaD_Testbeds}.
		The aerial distance between the two network nodes is approximately $\SI{200}{m}$ and the fibre length is approximately $\SI{400}{m}$.
		Schematic perspective view; map data © OpenStreetMap contributors~\cite{OpenStreetMap}.
		\textbf{(b)} Schematic of the experimental setup.
		A \acrfull{qd} source emits photons in the optical C-band.
		The combination of an \acrfull{eom} operated at a switching frequency of $\SI{40}{MHz}$ and a \acrfull{pbs} allows us to route two consecutively emitted photons into separate spatial modes.
		For more details on the \gls{qd} setup, see Ref.~\cite{Hauser2026_2}. 
		A \acrfull{hwp} and a \acrfull{qwp} in the path of each photon allow us to prepare the polarization state of each qubit.
		The photons are then coupled into single-mode fibres and sent to the second node.
		There, they are coupled into a photonic circuit and finally detected by off-chip \acrfullpl{snspd}. 
		For all measurements, we choose a coincidence window of $\SI{1}{ns}$.
		\textbf{(c)} Enlarged schematic of the integrated photonic circuit.
		The circuit is based on the \acrlong{soi} material platform.
		Using \acrlongpl{2dc}, the polarization-encoded qubits are coupled into the chip and converted to path encoding.
		The photons are routed via strip waveguides with a width of $\SI{450}{nm}$ and a height of $\SI{220}{nm}$.
		Integrated \acrfullpl{mzi}, each consisting of two \acrfullpl{mmi} and a thermo-optic phase shifter between them, allow for on-chip qubit state manipulation.
		In the first section of the chip, an integrated $CZ$ gate, consisting of three \acrshortpl{mzi} with the phase shifters $\gamma_{C1}$, $\gamma_{C2}$, and $\gamma_{C3}$, entangles the incoming qubits.
		The $CZ$ gate requires post-selection and has a success probability of $1/9$.
		In the second section, an outer phase shifter $\gamma_{q1}$ and an \acrshort{mzi} with the phase shifter $\gamma_{q2}$ per qubit $q$ set arbitrary measurement bases.
		Standard \acrlongpl{gc} are used to couple the photons out of the chip.
		Further technical details of the chip are given in Ref.~\cite{Zatsch2025}.
		}
\end{figure*}
Our setup is distributed over two labs which are part of the Stuttgart Quantum Network~\cite{SQuaD_Testbeds}, as shown in Fig.~\ref{fig:setup/setup}(a).
The two labs are located in two different buildings separated by an aerial distance of approximately $\SI{200}{m}$ and are connected via underground single-mode optical fibres of approximately $\SI{400}{m}$ length.
A detailed schematic of the full optical setup is presented in Fig.~\ref{fig:setup/setup}(b).
At the \gls{qd} node, we can prepare arbitrary two-qubit product states using polarization encoding.
These states are transmitted via single-mode optical fibres to the chip node.
We observe a stable polarization in the fibre link over a period of more than $\SI{12}{h}$.
Hence, we perform polarization compensation only once at the start of the measurement. 
At the chip node, the photonic qubits are coupled into a photonic circuit, which is visualized in Fig.~\ref{fig:setup/setup}(c).
An integrated $CZ$ gate~\cite{Hofmann2002,Ralph2002} is applied to the incoming two-qubit state to create the resource state for our \gls{mbqc} implementation.
By combining on-chip \glspl{mzi} and off-chip \glspl{snspd}, we are able to measure both qubits in arbitrary bases.

\begin{figure}
	\includegraphics[width=\columnwidth]{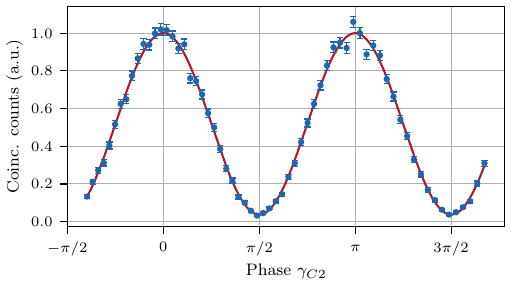}
	\caption{
        \label{fig:results/g2_hom}
		\Acrfull{tpi} measurement of two consecutively emitted photons after transmission through the fibre link, measured on our integrated photonic circuit.
		The normalized coincidences are visualized in blue with Poissonian uncertainties.
		We determine a raw \gls{tpi} visibility of $\SI{92.6 \pm 0.4}{\%}$ from a sinusoidal fit (red curve).
		}
\end{figure}
To verify single-photon emission from the \gls{qd}, we determine the second-order autocorrelation function using an \gls{mzi} as a beam splitter. 
We measure a value of $\gtwo = \SI{1.70 \pm 0.04}{\%}$, confirming the emission of single photons (see also Ref.~\cite{Hauser2026_2}).

For the \acrfull{tpi} measurement, both photons are routed into the \gls{mzi} containing $\gamma_{C2}$.
In this measurement, we sweep the phase $\gamma_{C2}$ and measure correlations between the outputs of the \gls{mzi}.
The result is presented in Fig.~\ref{fig:results/g2_hom}.
At $\gamma_{C2}=\pi$, we expect maximum coincidences $N_\text{max}$, and at $\gamma_{C2}=\pi/2$ minimum coincidences $N_\text{min}$.
The \gls{tpi} visibility is then calculated as~\cite{Adcock2021}
\begin{equation}
	V_\text{TPI} = \frac{N_\text{max} - 2 N_\text{min}}{N_\text{max}} = \SI{92.6 \pm 0.4}{\%} \,\text{.}
\end{equation}
To our knowledge, this is the highest reported raw \gls{tpi} visibility of a \gls{qd} emitting photons in the optical C-band.
With low multi-photon contribution and indistinguishability confirmed after the link, we next test whether the quantum link influences the quality of prepared qubit states.

\begin{figure}
	\includegraphics[width=\columnwidth]{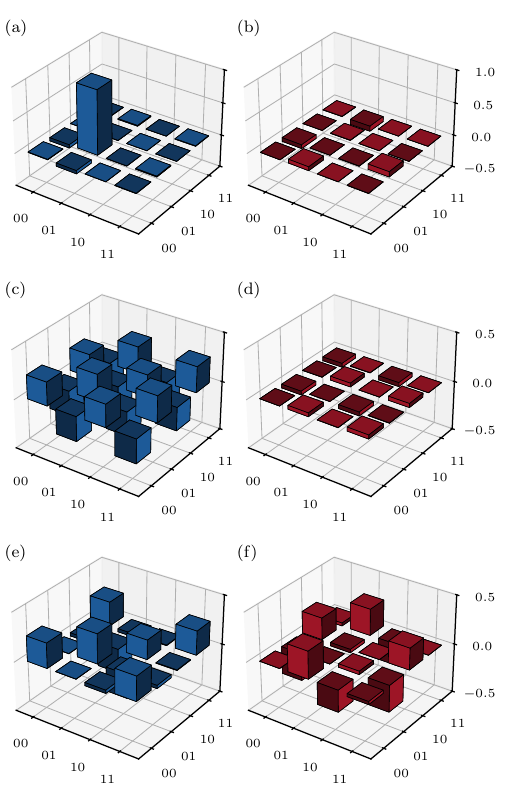}
	\caption{
        \label{fig:results/rho_0}
		Real and imaginary parts of the reconstructed density matrices of the two-qubit product states \textbf{(a,b)} $\ket{H,V}$, \textbf{(c,d)} $\ket{+,-}$, and \textbf{(e,f)} $\ket{+_\text{i},-_\text{i}}$.
		At the \gls{qd} node, we prepare the product states and transmit them to the chip node.
		There, they are coupled to the photonic chip via the \glspl{2dc} and projected into the measurement bases.
		We measure both qubits in all combinations of the Pauli bases.
		Using \acrlong{mle}, we reconstruct the density matrices, with uncertainties estimated assuming Poissonian counting statistics.
		We determine an average fidelity of $\SI{98.96 \pm 0.10}{\%}$ for the three states.
		}
\end{figure}
To this end, we prepare the three sets of states $\ket{H,V}$, $\ket{+,-}$, and $\ket{+_\text{i},-_\text{i}}$ and transmit them between the nodes.
These states are insensitive to on-chip gate errors and photon distinguishability.
At the chip node, the polarization-encoded qubits are coupled to the chip and converted to path encoding using the \acrfullpl{2dc}.
We then project them into the three Pauli bases to analyse the states.
The three reconstructed density matrices are visualized in Fig.~\ref{fig:results/rho_0}.
For each reconstructed density matrix $\rho$, we calculate the fidelity using the equation
$F = \expval{\rho}{\psi_\text{t}}$,
with $\ket{\psi_\text{t}}$ referring to the corresponding theoretically expected quantum state.
We determine an average fidelity of $\SI{98.96 \pm 0.10}{\%}$.
This result demonstrates that we can share qubit states between our two nodes.
We attribute the small decrease in fidelity to imbalances in coupling efficiencies of both polarizations and in detector efficiencies.

\begin{figure}
	\includegraphics[width=\columnwidth]{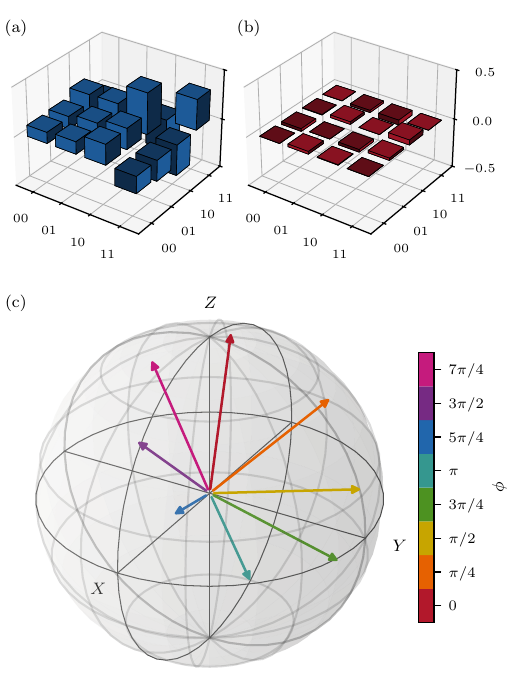}
	\caption{
        \label{fig:results/bloch_sphere}
		\textbf{(a)} Real and \textbf{(b)} imaginary part of the reconstructed density matrix of the two-qubit cluster state.
		At the \gls{qd} node, we prepare two unentangled qubits in the state $\ket{+,+}$, which are then entangled at the chip node using the integrated $CZ$ gate.
		We measure both qubits in all combinations of the Pauli bases.
		Using \acrlong{mle}, we reconstruct the density matrix, with uncertainties estimated assuming Poissonian counting statistics.
		We determine a fidelity of $\SI{86.7 \pm 1.1}{\%}$.
		\textbf{(c)} Bloch sphere representation of the rotation of the second qubit as a function of the computation angle $\phi$ of the first qubit.
		We measure the first qubit of the cluster state in eight rotated bases $M(\phi)$ and the second qubit in the three Pauli bases.
		This implements the output state of the second qubit as given in Eq.~\eqref{eq:results/q2_rotation}.
		For each $\phi$, we correct for the bit flip dependent on the measurement outcome $m$ of the first qubit in post-processing, reconstruct the density matrix of the second qubit's state using \acrlong{mle}, and calculate the corresponding Bloch vector for visualization.
		The average fidelity of the rotated states is $\SI{90.8 \pm 0.6}{\%}$, with uncertainties being estimated by assuming Poissonian counting statistics.
	}
\end{figure}
Combining our \gls{qd} photon source with the chip node's ability to process arbitrary input states, we show the network's capability to prepare entangled states.
We prepare the product state $\ket{+,+}$ at the \gls{qd} node and transmit it to the chip node.
There, we entangle the qubits on-chip using a post-selected $CZ$ gate with a success probability of $1/9$.
This prepares the resource two-qubit cluster state
\begin{equation}
	\label{eq:results/entangledstate}
	CZ\ket{+,+} = \frac{1}{2} \qty(\ket{0,0} + \ket{0,1} + \ket{1,0} - \ket{1,1}) \, \text{,}
\end{equation}
with a coincidence rate of $\SI{5.9}{cps}$ after the gate.
This state is locally equivalent to the maximally entangled Bell states.
The reconstructed density matrix is visualized in Fig.~\ref{fig:results/bloch_sphere}(a,b) and we obtain a fidelity of $\SI{86.7 \pm 1.1}{\%}$, clearly exceeding the $\SI{50}{\%}$ bound of separable states.
Since the product states reach the chip node with high fidelity, the fibre link and the polarization-to-path conversion at the \glspl{2dc} cause little of the remaining infidelity.
Instead, we attribute it mainly to residual distinguishability of the photons, which also limits the raw \gls{tpi} visibility, and to multi-photon emission.
To our knowledge, this is the first demonstration of a two-photon gate on a silicon photonic chip using single photons from a C-band \gls{qd}.

Using the prepared cluster state, we realize a small-scale proof-of-concept implementation of delegated \gls{mbqc} within our network.
For two qubits, this is equivalent to remote state preparation at the chip node~\cite{Pati2000,Bennett2001,Peters2005}.
Measuring the first qubit of the cluster state in the rotated basis $M\qty(\phi)$ defined by the eigenstates $\qty(\ket{0} \pm \text{e}^{\text{i}\phi}\ket{1} ) / \sqrt{2}$ prepares the second qubit in the state
\begin{equation}
	\ket{\text{q}_2} = X^m H R_\text{z}\qty(-\phi)\ket{+}
	\label{eq:results/q2_rotation}
\end{equation}
with $m \in \qty{0,1}$ being the measurement result of $M\qty(\phi)$, $X$ the Pauli-$X$ gate, $H$ the Hadamard gate, and $R_\text{z}$ the rotation gate around the $Z$-axis.
We implement this rotation in $\pi/4$ steps and confirm the output states by measuring the second qubit in the three Pauli bases.
The average fidelity of the eight rotated states is $\SI{90.8 \pm 0.6}{\%}$.
Fig.~\ref{fig:results/bloch_sphere}(c) shows that the Bloch vector of the second qubit rotates around the $X$-axis, as Eq.~\eqref{eq:results/q2_rotation} predicts.
The reduction in fidelity to the ideal state is mostly caused by the offset of the rotated states towards the $\ket{-}$ state on the Bloch sphere.
Nevertheless, the rotated states' fidelities exceed the resource state fidelity, because single-qubit states are less sensitive to some two-qubit errors.

\section{Discussion}
We combine a \gls{qd} single-photon source emitting in the optical C-band and a silicon photonic circuit across two nodes of the Stuttgart Quantum Network.
The raw \gls{tpi} visibility of $\SI{92.6 \pm 0.4}{\%}$ exceeds the values of $\SI{71.9 \pm 0.2}{\%}$ and $\SI{91.7 \pm 0.2}{\%}$ previously reported for \glspl{qd} emitting in the optical C-band~\cite{Kim2025,Hauser2026}. 
The slight improvement over the value in Ref.~\cite{Hauser2026} is likely due to better mode overlap at the integrated beam splitter than at the in-fibre beam splitter used there.
Our results show that the generated photons stay indistinguishable after transmission, and the cluster state fidelity of $\SI{86.7 \pm 1.1}{\%}$ certifies the successful entanglement operation.
This demonstrates the first two-photon gate on a silicon photonic chip operated with single photons from a \gls{qd} emitting in the optical C-band.
Furthermore, we observe that the fibre link of our network is very stable.
During the total measurement time of approximately $\SI{6}{h}$, we do not observe a change in the fidelity of the two-qubit cluster state over multiple measurement repetitions.

The experiment has the structure of a client-server architecture for delegated quantum computing.
The sending node acts as the client, only preparing single-qubit states, and the receiving node acts as the server, entangling the qubits and performing all measurements on a reconfigurable chip.
The network therefore splits state preparation and processing between two nodes, while the computation itself takes place at the receiving node.
Such a network structure is also required for more advanced delegated quantum computing tasks, for example blind quantum computing~\cite{Broadbent2009,Barz2012,Fitzsimons2017,Wehner2018}.
Our experiment implements the client-server structure with a deterministic telecom single-photon source and a silicon photonic server, the two ingredients needed to scale protocols over fibre networks.

Future steps include increasing the brightness of the \gls{qd} source and reducing overall losses to raise the photon rates of the experiments. 
Combined with circuits that process more qubits and fast on-chip modulators, this would enable larger cluster states and more advanced protocols for delegated quantum computing, as well as multi-party quantum communication. 
Our results show that telecom \gls{qd} sources and silicon photonic circuits are a promising combination for scalable nodes of fibre-based quantum networks. 
As both technologies continue to mature, they bring distributed quantum information processing over existing fibre infrastructure within reach.

\section{Acknowledgements}
We acknowledge support from the Federal Ministry of Research, Technology and Space (BMFTR, projects SiSiQ: FKZ 01N14920, PhotonQ: FKZ 01N121124A \& 01N121124B, QR.N: FKZ 16KIS2207, TD.QR: FKZ 16KISS026, QCyber: FKZ 16KIS2590K), the Deutsche Forschungsgemeinschaft (DFG, German Research Foundation, 431314977/GRK2642, 516238647/SFB1667, 563437379/SPP2514), the Carl Zeiss Foundation, and the Center for Integrated Quantum Science and Technology (IQST).

We thank Christian Schweikert and Wolfgang Vogel for providing the design of the two-dimensional grating couplers. 
We also thank Simone E. D'Aurelio for support with the measurement software and Tim Engling for helpful discussions.

\section{Data Availability}
The data are available from the corresponding author upon reasonable request.

\section{Code Availability}
The analysis code is available from the corresponding author upon reasonable request.

\section{Conflict of Interest}
All authors declare no financial or non-financial competing interests.

\section{References}
\bibliography{bibfile.bib}

\end{document}